# Uncertainty-aware deep learning for downscaling air quality concentrations

Lauren Stella[1], David Topping[1] and Matthew L. Thomas[1,2]

[1] Department of Earth and Environmental Science, University of Manchester, Manchester, UK
[2] National Centre for Atmospheric Sciences, University of Manchester, Manchester, UK

## Abstract

Air pollution is a leading environmental risk factor to human health worldwide. Fine particulate matter ($PM_{2.5}$) is of particular concern due to its ability to penetrate the lungs and enter the cardiovascular system, contributing to respiratory disease, cancer and early mortality. Accurate, high-resolution exposure estimates are therefore essential for assessing health risk and informing effective intervention strategies. However, regulated ground monitoring networks offer limited spatial coverage, and remote sensing and chemical transport models (CTMs) often fail to resolve local-scale variation in $PM_{2.5}$ concentrations. A further limitation is that most machine learning approaches to this problem are deterministic, providing no indication of predictive confidence. This study addresses both gaps with a Bayesian deep learning framework that downscales coarse CAMS CTM output to 1 km resolution by leveraging fine-scale land use, population and meteorological covariates and trained against ground observations. Predictive uncertainty was quantified via Monte Carlo dropout, a Bayesian approximation method that adds minimal computational cost. The model achieved strong deterministic accuracy ($R^2 = 0.814$) with well-calibrated, if slightly conservative, predictive intervals (95% coverage = 0.969) on held-out test data, offering a scalable approach for high-resolution exposure mapping with quantified uncertainty.

# 1. Introduction

Air pollution is a major threat to human health and has been linked to a range of health outcomes including asthma, cardiovascular disease, cancer and premature death (Bernstein *et al.*, 2004; Environmental Audit Committee, 2010; World Health Organisation, 2024). Fine particulate matter (particles with diameter ≤2.5 µm; $PM_{2.5}$) consists of suspended solid and liquid particles. These microscopic particles can penetrate deep into the respiratory system, contaminate the blood, and expose organs beyond the lungs, making $PM_{2.5}$ a leading risk factor and the focus of the current study (Feng *et al.*, 2016; Manisalidis *et al.*, 2020).

Epidemiological studies will often require spatially and temporally resolved air quality information to assess cohort exposure. Sparsely located air quality ground monitor (GM) stations leave gaps of unvalidated pollutant concentrations, and so nearest-monitor assignment or interpolation is often used to fill these gaps, producing exposure misclassification, and consequently, biased health effect estimates. Assessments of regulatory compliance with national air quality standards and intervention strategy impact face the same issues and risks neglecting high pollutant hotspots. For these purposes, we require high-resolution pollutant concentration estimates as well as well-calibrated prediction uncertainty.

No single data source can meet both requirements alone. Satellite retrievals, chemical transport models (CTMs), and low-cost sensors each extend spatial and temporal coverage beyond ground monitors, but each also introduces its own form of uncertainty into the exposure field. GMs are the regulatory standard but have spatial uncertainty, often preferentially sampled toward major roads and cities. Satellites offer wide spatial coverage but coarse resolution, limited temporal frequency, and rely on indirect proxies like aerosol optical depth (AOD) whose relationship with surface $PM_{2.5}$ varies spatially and temporally, further compounded by cloud cover and surface reflectance (Chudnovsky *et al.*, 2012; Chang, Hu and Liu, 2014). CTMs produce physically consistent and often high frequency estimates over large areas but are computationally costly, coarse and sensitive to emissions uncertainty (Brauer et al., 2016). Low-cost sensors enable dense real-time monitoring but introduce measurement uncertainty through calibration drift and sensitivity to humidity and temperature (Clements *et al.*, 2017). Given these complementary strengths but distinct sources of uncertainty of each data source, data fusion has become central to improving both the accuracy and the confidence of exposure estimates.

Beyond the choice of data source, the modelling framework itself determines whether this uncertainty can be captured. Early downscaling methods such as kriging exploit spatial autocorrelation in monitoring data to produce statistically principled uncertainty estimates, but ignore auxiliary predictors known to influence $PM_{2.5}$, such as land use and meteorology. Regression and calibration-based approaches (Eeftens *et al.*, 2012; Huang, Zhang and Bi, 2017; Zhang *et al.*, 2018) incorporate these predictors and improve local accuracy, but typically quantify uncertainty post hoc, if at all, and produce unstable estimates in data-sparse regions (Kloog *et al.*, 2014; Brauer *et al.*, 2016). Bayesian downscaling and melding frameworks address this by jointly modelling observations and auxiliary data sources, propagating uncertainty throughout the estimation process (Fuentes and Raftery, 2005; Berrocal, Gelfand and Holland, 2010; Chang, Hu and Liu, 2014); however, their reliance on computationally intensive inference limits scalability to high-resolution, high-frequency prediction (Shaddick *et al.*, 2018). Machine learning (Stafoggia *et al.*, 2019; Schneider *et al.*, 2020) and deep learning methods (Huang, Zhang and Bi, 2017; Wen *et al.*, 2019; Pak *et al.*, 2020) have since demonstrated an ability to scale to large, heterogeneous datasets and learn complex non-linear spatiotemporal patterns, but remain largely deterministic, offering no formal measure of predictive confidence. Bayesian deep learning has emerged as a means of reuniting these strengths, yet its application to $PM_{2.5}$ downscaling remains limited, typically restricted to temporal forecasting or reliant on densely and regularly monitored study areas (Mokhtari *et al.*, 2021; Kirkwood *et al.*, 2022; Nguyen *et al.*, 2023).

The aim of this study is to develop a Bayesian deep learning model for $PM_{2.5}$ downscaling using gridded CTM outputs and ground monitor observations. This aim is achieved through the following objectives:

- To relate ground monitoring observations with auxiliary datasets, including CTM outputs, meteorological variables, land use and population data.
- To develop a deep learning framework capable of learning spatial representations of gridded atmospheric data.
- To incorporate uncertainty quantification within the modelling framework.

# 2. Methods

A two-stage modelling framework was developed to address the limited coverage of $PM_{2.5}$ monitoring and to produce uncertainty-aware $PM_{2.5}$ estimates. Stage-1 increases the number of sites available for Stage-2. This is necessary as downscaling relies on ground observations to correct the CAMS $PM_{2.5}$ field, so the more monitoring sites available, the more of the domain is constrained by observations rather than extrapolation. Additionally, the Stage-2 deep learning model requires many training examples to automatically learn spatial features from the CAMS input. Therefore, in Stage-1, missing $PM_{2.5}$ observations were reconstructed at stations measuring only $PM_{10}$ using traditional machine learning models trained on stations that measure both pollutants. In Stage-2, the enhanced monitoring dataset was used to train a Bayesian deep learning model which combines spatial dependencies from CAMS $PM_{2.5}$ fields with auxiliary spatiotemporal predictors to estimate $PM_{2.5}$ observations and their predictive uncertainty on a 1 km grid.

## 2.1 Data and preprocessing

PM observations from GM stations across Europe were obtained from the European Environment Agency (EEA) for the period 2020-2024, aggregated to monthly averages, and log-transformed to reduce skewness and ensure non-negative $PM_{2.5}$ predictions (European Environment Agency, 2026). Stations measuring $PM_{10}$ and $PM_{2.5}$ are displayed in the Supplementary Material. Spatiotemporal predictors, including month, year, latitude, longitude, and station type were derived from observation metadata. For Stage-2, additional auxiliary variables were utilised, including land use from the 2018 CORINE Land Cover dataset (Copernicus Land Monitoring Service, 2020), elevation data from the SRTM Digital Elevation Database version 4.1 (Jarvis, A., *et al.*, 2008), meteorological variables temperature, wind, pressure, precipitation and sunlight from the ERA5 Reanalysis (Hersbach *et al.*, 2023), and population data based on the Global Human Settlement Layer (Pesaresi *et al.*, 2024). Gridded datasets were temporally aggregated to monthly averages where necessary and matched to monitoring stations using the nearest grid cell. Additionally, CAMS CTM $PM_{2.5}$ estimates were used as spatial image inputs for the deep learning framework (Copernicus Atmosphere Monitoring Service, 2021).

## 2.2 Stage-1

A machine learning model testbed was developed to predict $PM_{2.5}$ concentrations in monitors where only $PM_{10}$ data were available. Linear Regression, Random Forest, XGBoost, CatBoost and LightGBM algorithms were evaluated; short summaries of their unique properties are provided below. Models were trained using observations from stations co-measuring $PM_{2.5}$ and $PM_{10}$. The dataset was randomly divided into training (80%) and testing (20%) subsets. $PM_{2.5}$ predictions were back-transformed to the physical space before performing model assessment according to coefficient of determination ($R^2$) and root mean square error (RMSE). Model selection was implemented using 10-fold cross-validation (CV), whereby the training set is randomly split into 10 folds and the model is trained on all but one fold which is held out for model assessment. This is repeated for all possible folds, and the $R^2$ prediction metric is averaged. Tree-based algorithms have many trainable parameters; therefore, hyperparameter optimisation was conducted using an Automated Machine Learning framework according to the $R^2$ score. The best performing ML algorithm was selected based on the CV score and subsequently used to reconstruct missing $PM_{2.5}$ observations.

Linear regression is used as a baseline and assumes linear relationships between the target and covariates. Since $PM_{2.5}$ forms a large part of $PM_{10}$, the two are strongly correlated at most sites, and linear models of this relationship are commonly used to estimate missing $PM_{2.5}$ values. Instead, tree-based methods can capture non-linear relationships and interactions between predictors. Variants of the decision tree algorithm were applied to test which algorithm was optimal for imputing missing $PM_{2.5}$ observations in order to have the lowest error possible propagated to Stage-2. Random Forest is popularly used to predict air pollution concentrations. The model is an ensemble of decision trees based on bootstrap sampling, while XGBoost, CatBoost and LightGBM are gradient boosting algorithms that iteratively minimise prediction error through sequential tree building (Breiman, 2001; Elith, Leathwick and Hastie, 2008). The XGBoost variant is highly efficient, using parallel learning for the node splitting process, and distributed learning and out-of-core computation to handle high memory load (Chen and Guestrin, 2016). The CatBoost variant was designed to handle categorical data more effectively and uses oblivious tree structure with ordered boosting to mitigate target leakage during training (Prokhorenkova *et al.*, 2018). Finally, LightGBM improves the efficiency and scalability of gradient boosting by using Gradient-based One-Side Sampling, which prioritises data with larger gradients during splitting, and Exclusive Feature Bundling, which reduces feature dimensionality by combining mutually exclusive features (Ke *et al.*, 2017). Together, these techniques substantially accelerate training while preserving predictive accuracy.

## 2.3 Stage-2

### 2.3.1 Model overview

A Bayesian convolutional neural network (BCNN) was developed to estimate surface-level $PM_{2.5}$ concentrations with associated predictive uncertainty. The model followed a similar setup to the geochemical mapping application in Kirkwood et al. (2022) with adjustments to the model architecture and an additional optimisation strategy. The model is trained to predict the ground-based $PM_{2.5}$ observations provided in Stage-1. For each $PM_{2.5}$ label, the input data consists of a 32 x 32 image of CAMS CTM $PM_{2.5}$ data at 1 km cell resolution, centred on the monitoring site and matched temporally to the reading time using bilinear interpolation. An illustration of the image extraction process is provided in the Supplementary Material. The neural network additionally processes auxiliary variables consisting of time, coordinates, elevation, land use, population and meteorology. Together, the CAMS images provide coarse resolution spatial information which become corrected by higher resolution spatiotemporal predictors as well as ground observations during training.

### 2.3.2 Model architecture

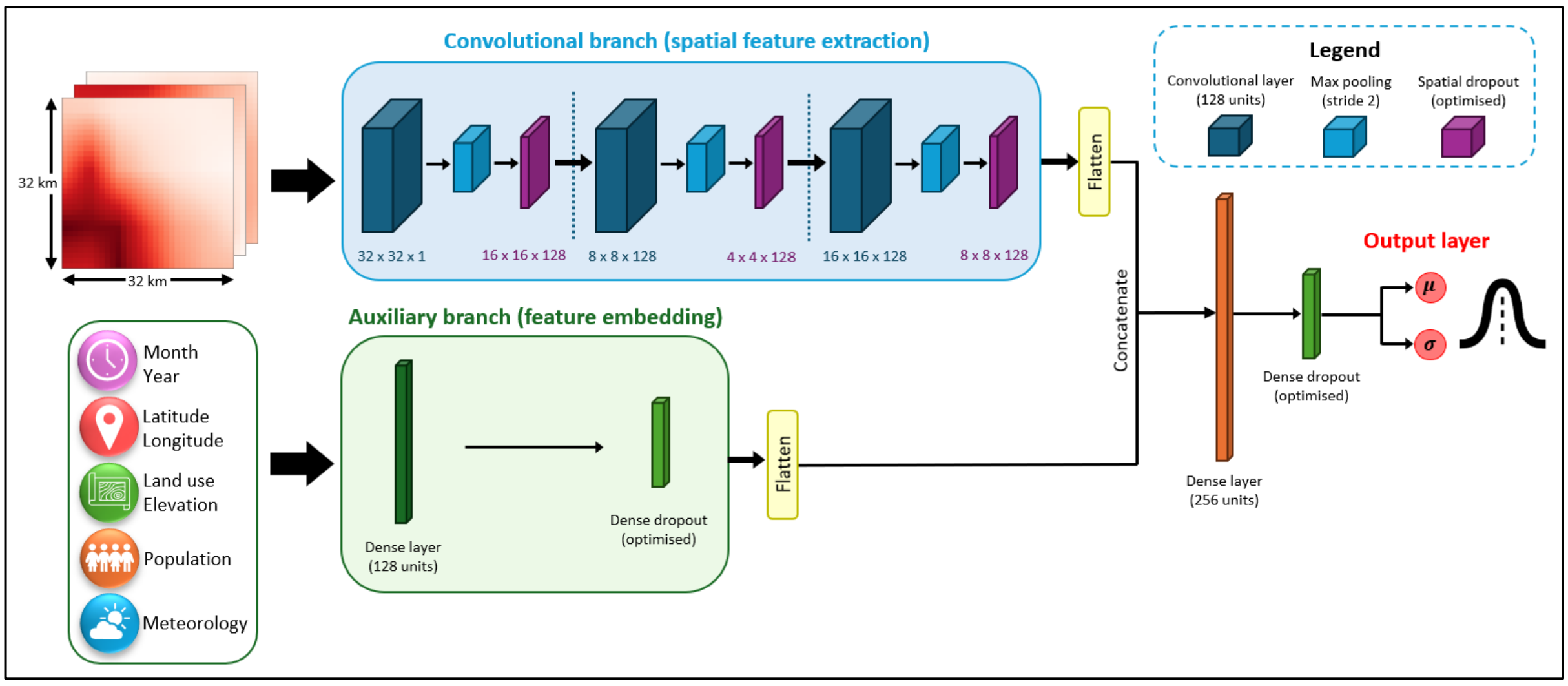

**Figure 1** Overview of our BCNN architecture. For each input, a CAMS $PM_{2.5}$ image gets processed through three convolutional blocks and related spatiotemporal covariates are processed through dense layers. These embeddings are concatenated and undergo additional processing before outputting the two parameters of the predictive distribution.

The model was implemented in TensorFlow, following setup similar to Kirkwood et al. (2022). As illustrated in Figure 1, the framework has a dual input architecture. The first input is the CAMS $PM_{2.5}$ image centred at the site. The second is a vector of emission proxies (time, location, elevation, land use, population and meteorology).

The CAMS input is processed by a convolutional neural network (CNN) which learns spatial features directly from gridded input which retain the spatial structure of the CTM field relative to the GM site. The convolutional branch consists of three convolutional blocks, each consisting of a convolutional layer with 192 filters and 3x3 kernels, a max pooling layer with size 3 x 3 and stride 2, and spatial dropout. Each block halves the spatial dimensions of the feature maps, from 32 x 32 to 3 x 3, and widens the area of the image that each feature summarises. The auxiliary branch is simpler, consisting of a 128-unit dense layer which maps the spatiotemporal auxiliary variables to a learned embedding. The outputs of the two branches are concatenated and passed through a further dense layer (256 units) with dropout. This lets the model learn interactions between spatial features of the CTM field and the auxiliary predictors, for example how the effect of a nearby hotspot varies with season or meteorology. Rectified linear unit (ReLU) was used in all hidden layers. The final output layer predicts the parameters of the target Gaussian distribution, namely the predicted mean, $\mu$, and the self-learned variance, $\sigma^2$.

Let $s = 1, \ldots, n$ index the ground $PM_{2.5}$ observations, where each observation corresponds to a monitoring site–month pair. We write $\mathbf{x}_s = \{\mathbf{X}_s^{\text{CTM}}, \mathbf{x}_s^{\text{aux}}\}$ for the inputs associated with observation $s$, where $\mathbf{X}_s^{\text{CTM}} \in \mathbb{R}^{32 \times 32}$ is the CTM $PM_{2.5}$ image centred on the site location and $\mathbf{x}_s^{\text{aux}} \in \mathbb{R}^{19}$ is the vector of socio-environmental predictors. Each image is constructed by bilinear interpolation of the CTM field onto a regular 32 x 32 grid centred on the site coordinates and is taken from the CTM month that matches the month of the ground observation.

Our probability model $p(Y_s|\mathbf{x}_s, \mathbf{w})$ for the observed ground $PM_{2.5}$ concentration $Y_s$ given these inputs and the network weights $\mathbf{w}$, is defined as:

$$Y_s|\mathbf{x}_s, \mathbf{w} \sim \mathcal{N}(\mu(\mathbf{x}_s, \mathbf{w}), \sigma(\mathbf{x}_s, \mathbf{w})^2)$$

$$\mu(\mathbf{x}_s, \mathbf{w}) = g(layer_{final})$$

$$\sigma(\mathbf{x}_s, \mathbf{w})^2 = \log\left(\exp\left(h(\mathrm{layer}_{final})\right) + 1\right) + 10^{-6},$$

where $g(\cdot)$ and $h(\cdot)$ denote the two units of the output layer. While the $\mu$ is unconstrained, the $\sigma^2$ must be positive; therefore, a softplus link is applied plus a small constant to constrain the predicted variance to be positive and prevent the negative log-likelihood (NLL) from blowing up/diverging.

Because our network has two inputs, $\mathrm{layer}_{final}$ is formed by combining a convolutional branch with a dense branch:

$$\mathrm{layer}_{final} = f([f_{CTM}(\mathbf{X}_s^{CTM}) \parallel f_{aux}(\mathbf{x}_s^{aux})])$$

where $\parallel$ denotes concatenation, $f_{\mathrm{CTM}}$ the convolutional branch, $f_{\mathrm{aux}}$ is the dense branch, and $f$ is the fully connected layer applied to the concatenated output; all are parameterised by $\mathbf{w}$.

### 2.3.3 Uncertainty estimation

A standard neural network is trained to a single set of weights, so it gives the same prediction for a given input every time. During training, these model weights are updated to minimise prediction error through a process called back-propagation. Because the result is a single point estimate of the weights, the model uncertainty cannot be inferred from this. We extend the deep learning framework to perform approximate Bayesian inference using MC dropout as described in Gal and Ghahramani (2016), enabling aleatoric and epistemic uncertainty to be estimated. Aleatoric uncertainty stems from the intrinsic randomness of the underlying process, such as measurement error, and is irreducible, while epistemic uncertainty arises from limited knowledge of the process and can be reduced with more data or a better model (Kiureghian and Ditlevsen, 2009; Hüllermeier and Waegeman, 2021).

To capture aleatoric uncertainty, the network predicts both the mean and the variance of a Gaussian distribution for each observation and is trained by minimising the NLL loss function which corresponds to maximising the likelihood of the observed data under the predicted Gaussian distribution. This loss jointly penalises prediction error and regularises variance, encouraging the model to assign higher variance to inherently noisy observations.

Our deep neural network outputs the mean, $\mu(\mathbf{x}_s, \mathbf{w})$, and variance, $\sigma(\mathbf{x}_s, \mathbf{w})^2$, of a Gaussian distribution (Eq. 1), which provides our likelihood function for the neural network, $L_{NN}$. If we define the vector $\mathbf{y} = (y_1, \ldots, y_n)$ to be the observed data on $Y_s$, then the likelihood is the joint probability of the data $\mathbf{y}$ given specific values of $\mu(\mathbf{x}_s, \mathbf{w})$, $\sigma(\mathbf{x}_s, \mathbf{w})^2$ and $\mathbf{w}$, given by

$$
\begin{aligned}
L_{NN} &= p\left(\mathbf{y} \mid \mu(\mathbf{x}_s, \mathbf{w}), \sigma(\mathbf{x}_s, \mathbf{w})^2, \mathbf{w}\right) \\
&= \prod_{s=1}^{n} p\left(y_s \mid \mu(\mathbf{x}_s, \mathbf{w}), \sigma(\mathbf{x}_s, \mathbf{w})^2, \mathbf{w}\right) \\
&= \prod_{s=1}^{n} \frac{1}{\sqrt{2\pi\sigma(\mathbf{x}_s, \mathbf{w})^2}} \exp\left(-\frac{(y_s - \mu(\mathbf{x}_s, \mathbf{w}))^2}{2\sigma(\mathbf{x}_s, \mathbf{w})^2}\right)
\end{aligned}
$$

The network loss is in practice minimised over mini batches by stochastic gradient descent. Batch size is included as a hyperparameter to be optimised by Optuna during training.

Epistemic uncertainty captures the incomplete knowledge of a system of interest and can be minimised through model improvements and increased training data (Kiureghian and Ditlevsen, 2009; Hüllermeier and Waegeman, 2021).

To quantify epistemic uncertainty, we require the posterior distribution over the network weights, $p(\mathbf{w} \mid \mathbf{y})$, given the observed data $\mathbf{y}$. Following Gal and Ghahramani (2016), our prior is constructed from a set of fixed weights $\beta$, initialised using He normal initialisation with biases set to zero, together with a Bernoulli random variable $z \sim \text{Bern}(\pi)$ associated with each unit of the network, where $\pi = \Pr(z = 1)$. The distribution over weights is then $p(\mathbf{w}) = \beta z$, so that a weight is either active ($z = 1$) with probability $\pi$ or dropped out ($z = 0$) with probability $1 - \pi$, the latter being the dropout rate tuned as a hyper-parameter. In our network we specify two such rates, $1 - \pi_{\text{conv}}$ applied channel-wise in the convolutional branch and $1 - \pi_{\text{dense}}$ applied elementwise in the fully connected layers.

Monte Carlo dropout approximates the posterior by training the fixed weights $\beta$ with dropout active, minimising the NLL $-\log[p(\mathbf{y} \mid \mathbf{w})]$ by stochastic gradient descent, which equates to maximising the likelihood. Once training is complete, we take the Monte Carlo dropout distribution to be our posterior,

$$p(\mathbf{w} \mid \mathbf{y}) = \beta_{\text{TRAINED}} \, z.$$

Given this posterior, the posterior predictive distribution of the output $Y_s$ at any observation $s$, observed or unobserved, given the associated inputs $\mathbf{x}_s$, is

$$p(Y_s \mid \mathbf{x}_s, \mathbf{y}) = \int_{\mathbf{w}} p(Y_s \mid \mathbf{x}_s, \mathbf{w}) \, p(\mathbf{w} \mid \mathbf{y}) \, d\mathbf{w}$$

where $p(Y_s \mid \mathbf{x}_s, \mathbf{w})$ is our Gaussian model. We evaluate this integral by Monte Carlo integration, drawing $K$ independent sets of weights $\mathbf{w}_1, \ldots, \mathbf{w}_K \sim p(\mathbf{w} \mid \mathbf{y})$ by performing $K$ stochastic forward passes with dropout active, each of which yields a mean $\mu(\mathbf{x}_s, \mathbf{w}_k)$ and a variance $\sigma(\mathbf{x}_s, \mathbf{w}_k)^2$. We use $K = 100$.

The predictive mean is estimated as

$$\hat{y}_s = \frac{1}{K} \sum_{k=1}^{K} \mu(\mathbf{x}_s, \mathbf{w}_k),$$

and, by the law of total variance, the predictive variance decomposes into epistemic and aleatoric components,

$$\mathrm{Var}(Y_s \mid \mathbf{x}_s, \mathbf{y}) = \underbrace{\mathrm{Var}_{p(\mathbf{w}|\mathbf{y})}\left[\mu(\mathbf{x}_s, \mathbf{w})\right]}_{epistemic} + \underbrace{\mathbb{E}_{p(\mathbf{w}|\mathbf{y})}\left[\sigma(\mathbf{x}_s, \mathbf{w})^2\right]}_{aleatoric}$$

which we estimate from the $K$ samples as

$$\widehat{\mathrm{Var}}(Y_s \mid \mathbf{x}_s, \mathbf{y}) = \frac{1}{K-1} \sum_{k=1}^{K} \left(\mu(\mathbf{x}_s, \mathbf{w}_k) - \hat{y}_s\right)^2 \; + \; \frac{1}{K} \sum_{k=1}^{K} \sigma(\mathbf{x}_s, \mathbf{w}_k)^2.$$

### 2.3.4 Back-transformation to the original scale

Each MC dropout pass yields a Gaussian predictive distribution for log $PM_{2.5}$, so the full predictive distribution is a mixture of $K$ Gaussians. For simplicity, we approximate this mixture by a single Gaussian with the same mean $\hat{y}_s$ and total variance $\hat{\sigma}^2{}_s = \widehat{\mathrm{Var}}(Y_s \mid \mathbf{x}_s, \mathbf{y})$. Under this approximation, the $PM_{2.5}$ concentration expressed in $\mu g/m^3$ follows a lognormal distribution. Its mean is $\exp\left(\hat{y}_s + \frac{\hat{\sigma}^2{}_s}{2}\right)$, its variance is $\left(\exp(\hat{\sigma}^2{}_s) - 1\right)\exp\left(\widehat{2y}_s + \hat{\sigma}^2{}_s\right)$, its median is $\exp(\hat{y}_s)$, and its 95% prediction interval is $\exp(\hat{y}_s) \pm 1.96\, \hat{\sigma}^2{}_s$.

### 2.3.5 Training and optimisation

The dataset was randomly split into training (80%), validation (10%), and test (10%) subsets. Hyperparameters were tuned using Optuna (Akiba *et al.*, 2019), including learning rate, sampled log-uniformly over [$10^{-5}$, $10^{-2}$]; the two dropout rates, $1 - \pi_{\text{conv}}$ and $1 - \pi_{\text{dense}}$, each sampled uniformly over [0.2, 0.5]; and the batch size, selected from [16, 32, 64, 128]. The remaining architectural choices — the number of filters, kernel size, and layer widths — were fixed at the values reported in Section 2.3.1.

Candidate configurations were proposed by a Tree-structured Parzen Estimator (TPE) sampler, which models the distribution of hyper-parameters associated with high- and low-performing trials and preferentially samples from regions expected to improve on the current best result (Bergstra *et al.*, 2011). Each trial trained a model on the training set and was evaluated on the validation set, with the objective being the minimum validation NLL achieved over training. Optimising directly on the NLL means that configurations are selected for the quality of their full predictive distribution rather than for point-prediction accuracy alone. Specifically, the dropout rate determines the dispersion of the MC dropout posterior, so by tuning it according to NLL of a held-out predictive likelihood, we effectively select the prior that yields the best-calibrated predictive distribution.

Two mechanisms limited computational cost. Within each trial, early stopping halted training when the validation loss had not improved for 10 epochs, with the weights restored to those of the best epoch. Across trials, a successive halving pruner terminated configurations whose intermediate validation loss was uncompetitive with concurrent trials, allowing computational effort to be concentrated on promising regions of the search space (Jamieson and Talwalkar, 2016). A total of 300 trials were run, and the configuration attaining the lowest validation NLL was retained for the final model. The sampler was seeded to ensure the search is reproducible.

Randomly split training, validation, and testing sets (80/10/10 split of site–months) were used to determine the model’s ability to understand the data distribution. Additionally, temporal model performance was assessed by splitting the dataset temporally, allocating 2020-2022 for training, 2023 for validation, and 2024 for testing, and spatial model performance was determined by holding out the United Kingdom for testing. Model performance was evaluated on the held-out test set using predictive accuracy metrics $R^2$ and RMSE.

# 3. Results and Discussion

In Stage-1, a modelling testbed was implemented to impute missing $PM_{2.5}$ observations from the EEA dataset. Results are presented in Table 1. Tree-based algorithms substantially outperformed Linear Regression for $PM_{2.5}$ imputation, indicating the importance of leveraging non-linear relationships between $PM_{2.5}$ and its predictors. Gradient boosting algorithms achieved the highest predictive performance, with LightGBM producing the best overall results (CV $R^2 = 0.95$; test $R^2 = 0.97$, RMSE = 1.26 $\mu g/m^3$). Consequently, LightGBM was selected as our Stage-1 model for imputing missing $PM_{2.5}$ observations. Figure 2 demonstrates strong agreement between observed and predicted $PM_{2.5}$ concentrations for our chosen Stage-1 model. SHapley Additive exPlanations (SHAP) analysis identified $PM_{10}$, month, longitude and latitude as the dominant predictors suggesting that the model has learned the strong spatiotemporal structure of the $PM_{2.5}/PM_{10}$ relationship across Europe.

| Model | Validation $R^2$ | Test $R^2$ | Test RMSE ($\mu g/m^3$) |
| --- | --- | --- | --- |
| LightGBM | 0.952 | 0.965 | 1.26 |
| XGBoost | 0.949 | 0.961 | 1.32 |
| CatBoost | 0.935 | 0.946 | 1.56 |
| Random Forest | 0.916 | 0.936 | 1.70 |
| Linear Regression | 0.748 | 0.743 | 3.41 |

**Table 1** Performance comparison of $PM_{2.5}$ imputation models. Models were trained on log-transformed $PM_{2.5}$ and $PM_{10}$, and all evaluation metrics (test $R^2$ and RMSE) are reported in the original physical space after back-transformation.

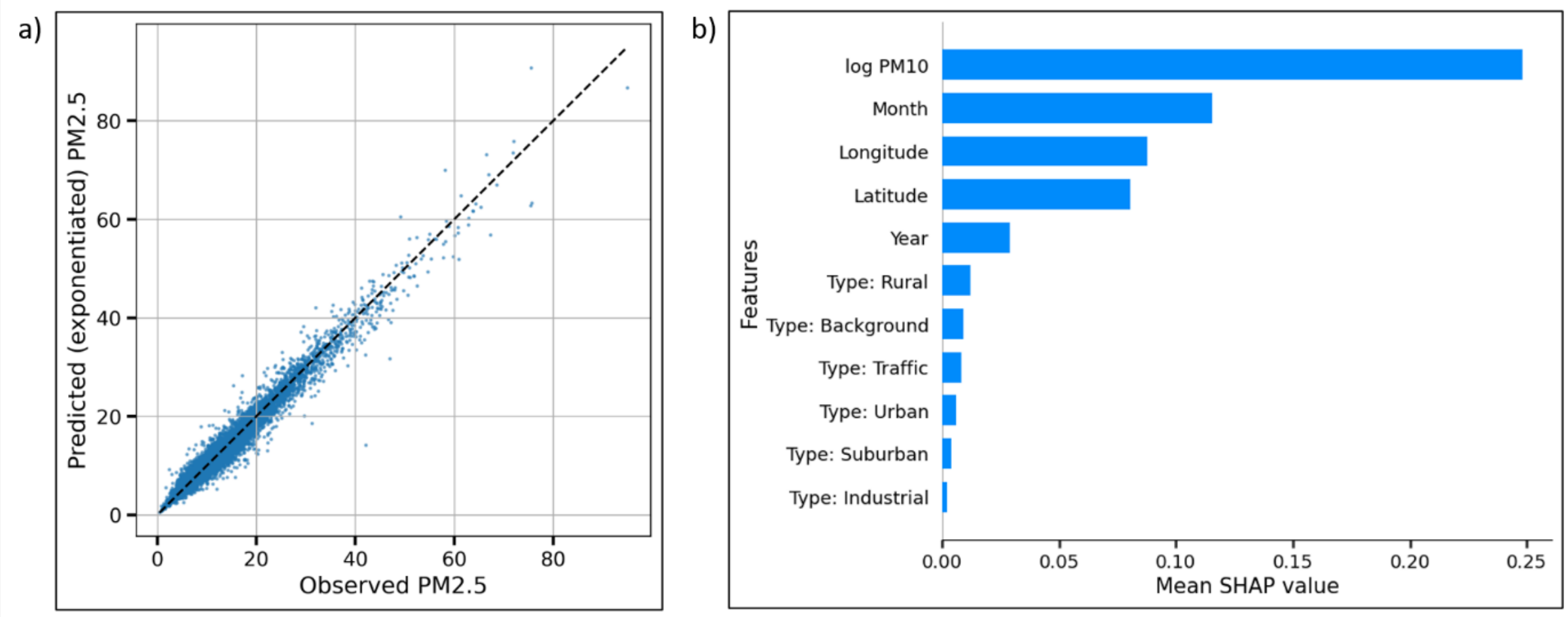

**Figure 2** Evaluating our chosen Stage-1 model. **a)** LightGBM observed vs predicted PM2.5 (back-transformed from log-space), with 1:1 line ($R^2 = 0.965$). **b)** LightGBM SHAP analysis demonstrating the relative importance of features.

In Stage-2, we fit the BCNN described in Section 2.3 to the Stage-1 observed and predicted ground observations of log $PM_{2.5}$. The convolutional branch handles the CAMS $PM_{2.5}$ images and the auxiliary branch processes a set of spatiotemporal predictors. To assess how much each group of auxiliary predictors contributes to BCNN performance, we undertake feature sensitivity experiments. These experiments differ only in the predictors passed to the auxiliary branch; the CTM image input is the same in all experiments. Details of the predictors and of the mutual information and autoencoder procedures are given in the Supplementary Material. The results for the seven configurations are given in Table 2.

| ID | Auxiliary predictors | Validation NLL | Test $R^2$ | Test RMSE ($\mu g/m^3$) | 95% coverage |
|---|---|---|---|---|---|
| **E0** | Baseline (time, coordinates, elevation) | -0.279 | 0.834 | 2.95 | 0.968 |
| **E1** | Baseline + land use | -0.282 | 0.824 | 3.04 | 0.974 |
| **E2** | Baseline + population | -0.206 | 0.848 | 2.83 | 0.970 |
| **E3** | Baseline + meteorology | -0.242 | 0.825 | 3.03 | 0.972 |
| **E4** | Baseline + land use, population and meteorology | -0.281 | 0.814 | 3.13 | 0.969 |
| **E5** | Mutual information selected variables | -0.238 | 0.804 | 3.21 | 0.972 |
| **E6** | Autoencoder latent variables | -0.199 | 0.798 | 3.26 | 0.970 |

**Table 2** Feature ablation results for the BCNN (2020–2024). Validation NLL is on the log scale. Test $R^2$ and RMSE are on the original scale ($\mu g/m^3$) after back-transformation. Lower NLL and RMSE, higher $R^2$, and coverage close to the nominal 0.95 indicate better performance.

Table 2 shows that the two evaluation criteria favour different configurations. Adding population (E2) gave the highest test $R^2$ and the lowest RMSE, but one of the poorest validation NLLs (−0.206). The full predictor set (E4) gave one of the lowest validation NLLs (−0.281), effectively tied with E1 and E0, but a lower test $R^2$ than E2. Validation NLL was the objective used for hyperparameter tuning; it rewards accurate means and well-calibrated predictive variances together, whereas $R^2$ and RMSE assess only the predictive mean. In addition, the random partition places observations from the same stations and months in both the training and test sets, so it mainly tests interpolation from site–months seen during training. High-resolution $PM_{2.5}$ concentration maps, however, require predictions at unmonitored locations and, for future applications, in unseen years. We therefore compared E2 and E4 under temporal and spatial holdout regimes (Section 2.3.5) to see whether the point-accuracy advantage of E2 holds when the model must extrapolate (Table 3). E4 was chosen over E1 and E0, which had similar NLLs, because it includes the land-use, population and meteorological predictors that the model can use to add detail below the CAMS grid scale.

| Sampling regime | Validation NLL | Test $R^2$ | Test RMSE ($\mu g/m^3$) | 95% coverage |
| --- | --- | --- | --- | --- |
| **E2** | | | | |
| Random | -0.206 | 0.848 | 2.83 | 0.970 |
| Temporal | -0.034 | 0.645 | 3.84 | 0.975 |
| Spatial | -0.134 | 0.514 | 1.97 | 0.900 |
| **E4** | | | | |
| Random | -0.281 | 0.814 | 3.13 | 0.969 |
| Temporal | -0.085 | 0.699 | 3.53 | 0.958 |
| Spatial | -0.153 | 0.566 | 1.86 | 0.906 |

**Table 3** Performance of E2 (baseline + population) and E4 (baseline + land use, population and meteorology) under random, temporal and spatial holdout regimes (Section 2.3.5). Validation NLL is computed on each regime’s validation set on log-scale. Test $R^2$ and RMSE are on the original scale ($\mu g/m^3$) after back-transformation.

Under the random regime, E2 outperformed E4 on test $R^2$ (0.848 vs 0.814). However, under both holdout regimes that require extrapolation, E4 performed better on every metric. In the temporal regime, E4 increased $R^2$ from 0.645 to 0.699, had a lower validation NLL (-0.085 vs -0.034) and achieved near-nominal 95% coverage (0.958 vs 0.975). In the spatial regime, E4 increased $R^2$ from 0.514 to 0.566. The advantage of E2 under random sampling therefore indicates better interpolation between monitored site–months rather than better generalisation. In addition, maps produced with E4 resolved more detailed $PM_{2.5}$ concentration maps, while E2 maps were smoother (Supplementary Material). Hence, E4 which uses latitude, longitude, month, year, elevation, land use, population and meteorological variables was selected as the Stage-2 model.

Figure 3 compares the predictions of our chosen Stage-2 model with observations for each holdout regime. Agreement is closest under the random regime, where the training and test sets share the same underlying probability distribution. Performance decreases when predicting an unseen year ($R^2 = 0.699$) but still maintains relatively good accuracy. Under the spatial regime, $R^2$ is lowest (0.57) but RMSE is also lowest (1.86 $\mu g/m^3$). This is because UK concentrations vary less (log-scale $\sigma = 0.35$) than the random ($\sigma = 0.51$) and temporal ($\sigma = 0.49$) test sets, as well as a narrower concentration range. As $R^2$ is sensitive to the variance of the target variable, reduced variability in the spatial holdout set leads to a lower proportion of explainable variance, even when absolute prediction errors are smaller. This is evident in Figure 3 where the spatial regime is clustered more tightly. The performance degradation in terms of $R^2$ under spatially held-out testing highlights the persistent challenge of spatial generalisation in air quality modelling, indicating that regional distribution shifts remain a key limitation.

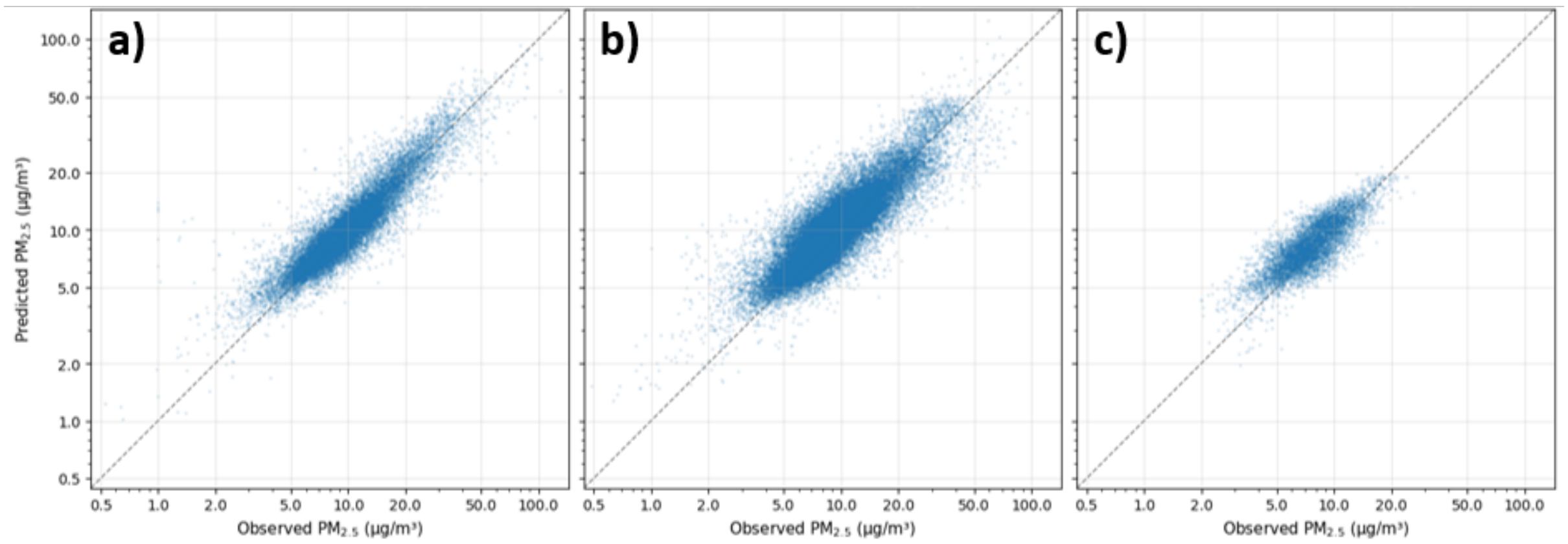

**Figure 3** Predicted versus observed mean $PM_{2.5}$ concentration ($µg/m^3$) on the test sets of the: **a)** random ($R^2 = 0.81$, RMSE = 3.13 $µg/m^3$); **b)** temporal ($R^2 = 0.70$, RMSE = 3.53 $µg/m^3$); and **c)** spatial ($R^2 = 0.57$, RMSE = 1.86 $µg/m^3$) holdout regimes (Section 2.3.5). Back-transformation applied to recover predictions and compute metrics on the original scale ($µg/m^3$). Both axes are logarithmic. The dashed line shows the 1:1 relationship.

Predictive distributions from our chosen Stage-2 model were produced for each month from January 2020 to December 2024 at every cell of a 1 km x 1 km grid covering the study domain. These are aggregated and presented as high-resolution $PM_{2.5}$ concentration maps and associated predictive variance within Figure 4. At 1 km resolution, the maps resolve features finer than the 10 km resolution of the CAMS input. Concentrations are highest in the Po Valley of northern Italy, urban areas in Poland, the Pannonian Basin and the western Balkans in South-Central Europe; specifically, within urban hubs of Croatia, Bosnia and Herzegovina and Serbia where mean concentrations exist up to 17 $µg/m^3$. A distinct urban hotspot is also evident around Istanbul, where median concentrations reach 16 $µg/m^3$. The lowest concentrations, typically below 5 $µg/m^3$ occur in the Scandinavian mountains, the Alps and the Scottish Highlands.

Predictive uncertainty displays a different spatial pattern. Variance is low across most of continental Europe but rises in mountainous regions, notably the Scandinavian mountains, the Alps, Scottish Highlands and the mountainous regions of south Italy. These regions combine low concentrations with complex terrain and sparse monitor coverage, likely forcing model predictions to rely on extrapolation beyond the training data and thus higher uncertainty.

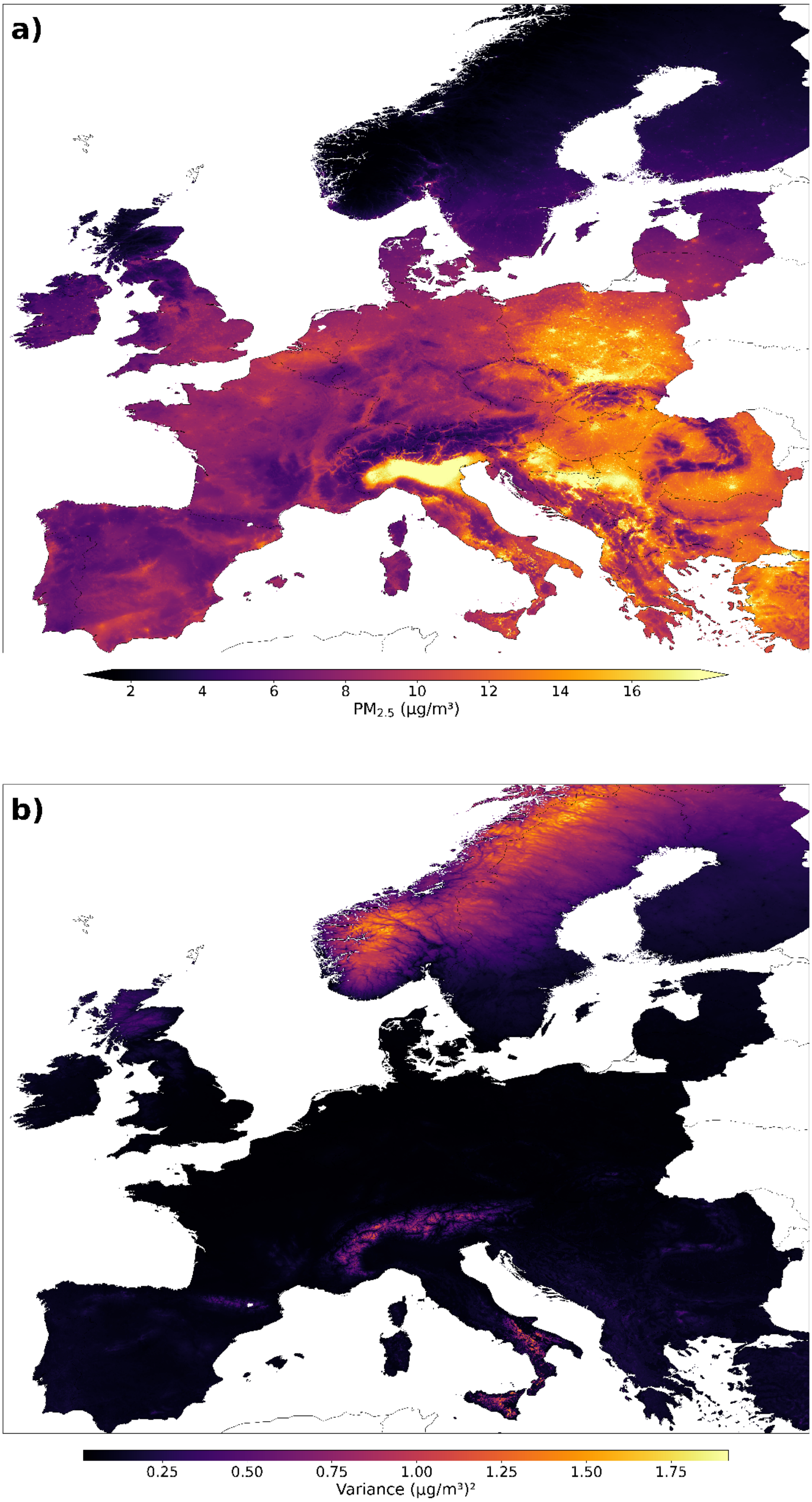

**Figure 4 a)** Back-transformed mean $PM_{2.5}$ concentration (2020-2024), colour scale clipped to the $1^{st}$-$99^{th}$ percentile. **b)** Mean predicted log-scale variance, unclipped.

The BCNN corrects 10 km CAMS $PM_{2.5}$ field towards ground observations using elevation, land use, population and meteorology to add sub-grid detail. Figure 5 compares input CAMS $PM_{2.5}$ (interpolated to the 1 km grid) and BCNN predictive mean for a high- and low-pollution month. Observations exceeding the 90th percentile of 2020-2022 $PM_{2.5}$ concentrations (19.98 $\mu g/m^3$) were counted for each month of the year 2024. January 2024 had the most exceedances (715), consistent with a documented transboundary $PM_{2.5}$ pollution episode on 9-15 January (Copernicus Atmosphere Monitoring Service, 2025), while May 2024 recorded only a single exceedance and was selected as a low-pollution reference.

During the polluted month, the BCNN adjusts CAMS in opposite directions across Europe. Concentrations are raised by about 1-3 $\mu g/m^3$ across lowland north-west Europe (Ireland, the UK, France, Belgium, Netherlands, Luxembourg and western Germany) and over Romania and Bulgaria. They are lowered by up to 3-4 $\mu g/m^3$ over Poland, Czechia, eastern Germany and Slovakia, where CAMS predicts the highest concentrations. In mountainous areas such as the Alps, the BCNN also resolves sharp contrasts between valleys and ridges, consistent with pollutants trapped in valleys under winter inversions, which the 10 km CAMS grid cannot resolve. In May, the corrections are weaker and more uniform across bigger regions of Europe. The largest positive adjustments are over Spain and France, and small negative adjustments occur over the Alps, the Scottish Highlands, the Norwegian mountains and Anatolia, Turkey.

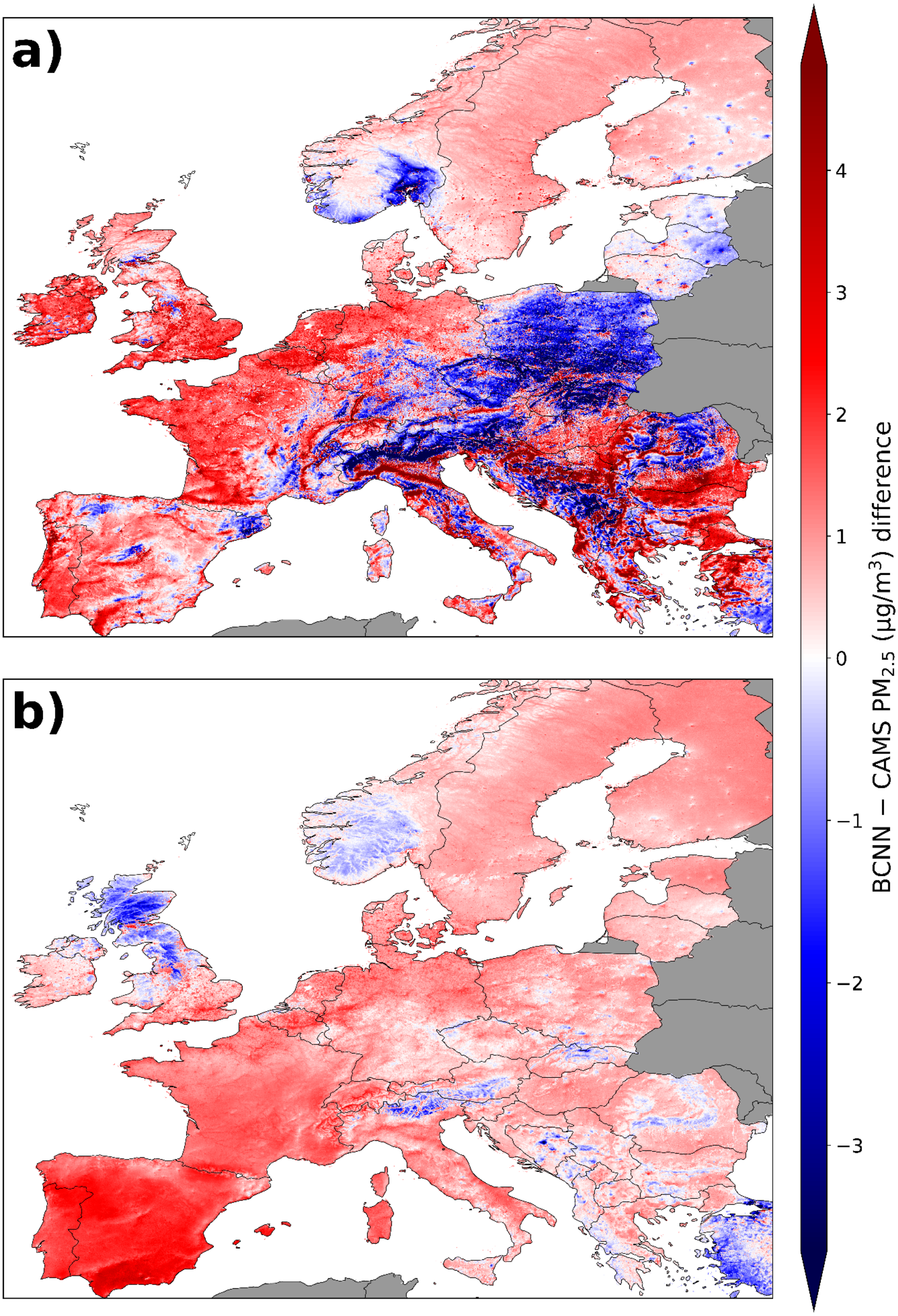

**Figure 5** Difference between BCNN predicted mean $PM_{2.5}$ and CAMS $PM_{2.5}$ concentrations for **a)** a polluted episode (January 2024) and **b)** a non-polluted episode (May 2024), both in real space units ($\mu g/m^3$). Red indicates BCNN predicts higher concentrations than CAMS; blue indicates BCNN predicts lower. Colour scale clipped to the 1st–99th percentile of the combined difference distribution across both months, centred on zero.

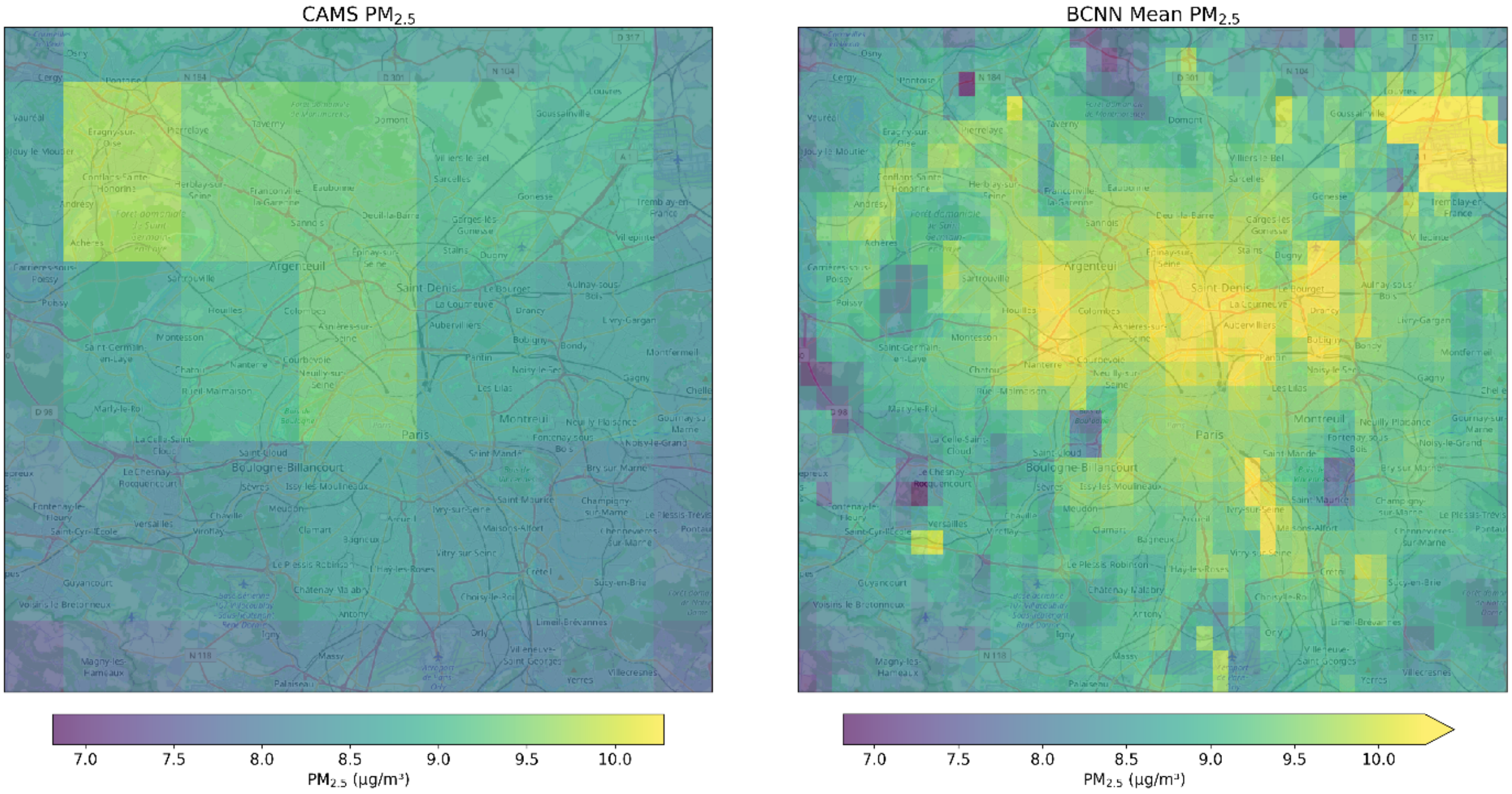

**Figure 6** Spatial comparison of CAMS $PM_{2.5}$ and BCNN downscaled mean predictions (clipped to the $98^{th}$ percentile) in $\mu g/m^3$ over Paris for May 2024 and displayed over a high-resolution OpenStreetMap basemap.

Figure 6 demonstrates the ability of the BCNN downscaling model to produce markedly more granular spatial patterns of $PM_{2.5}$ compared with the coarse-resolution CAMS input. The BCNN does not simply raise concentrations uniformly, it reconstructs lower concentrations over urban green areas and higher concentrations over central Paris and along major road corridors, with the highest predictions being over the Paris-Charles de Gaulle airport, likely driven by the model understanding the significance of ports as a PM source, derived from the CORINE 2018 land cover dataset. These within-city gradients are averaged out at CAMS resolution.

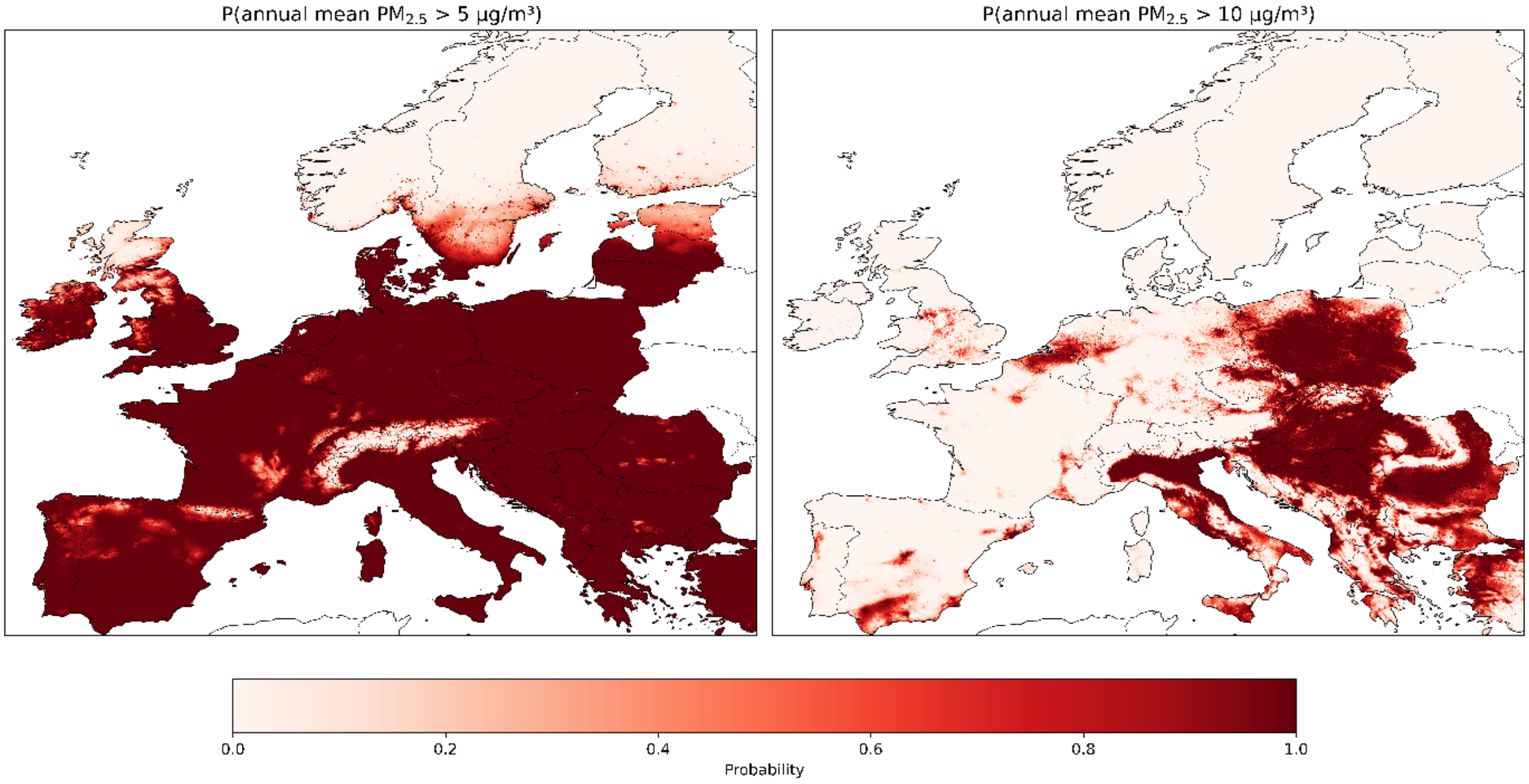

**Figure 7** Probability that the 2024 annual mean $PM_{2.5}$ concentration exceeds the 5 $\mu g/m^3$ WHO annual air quality guideline, and the 10 $\mu g/m^3$ EU 2030 annual limit, on each 1 x 1 km grid cell. For each cell, 2,000 annual means were simulated. Each simulation draws a log-scale concentration for every month from the BCNN predictive distribution, back-transforms it to $\mu g/m^3$ and averages over the 12 months. The probability is the proportion of simulated annual means above the threshold.

Figure 7 shows the BCNN probability that the 2024 annual mean exceeds the WHO annual air quality guideline level of 5 $\mu g/m^3$ (World Health Organisation, 2021) and the annual limit of 10 $\mu g/m^3$ set by the European Union from 2030 (European Union, 2024). Exceedance of the WHO level is near-certain across almost all of the study domain with the main exceptions of Norway, northern Sweden and Finland, and upland areas including the Scottish Highlands, the Alps and the Pyranees. Southern Sweden, southern Finland and Estonia show intermediate probabilities. Exceedance of the 10 $\mu g/m^3$ limit is concentrated in central and south-eastern Europe and is near certain. Outside of this, exceedance probabilities are close to zero, apart from some isolated hotspots in urban and industrial areas, for example south Netherlands and Belgium, Paris, Berlin and Madrid.

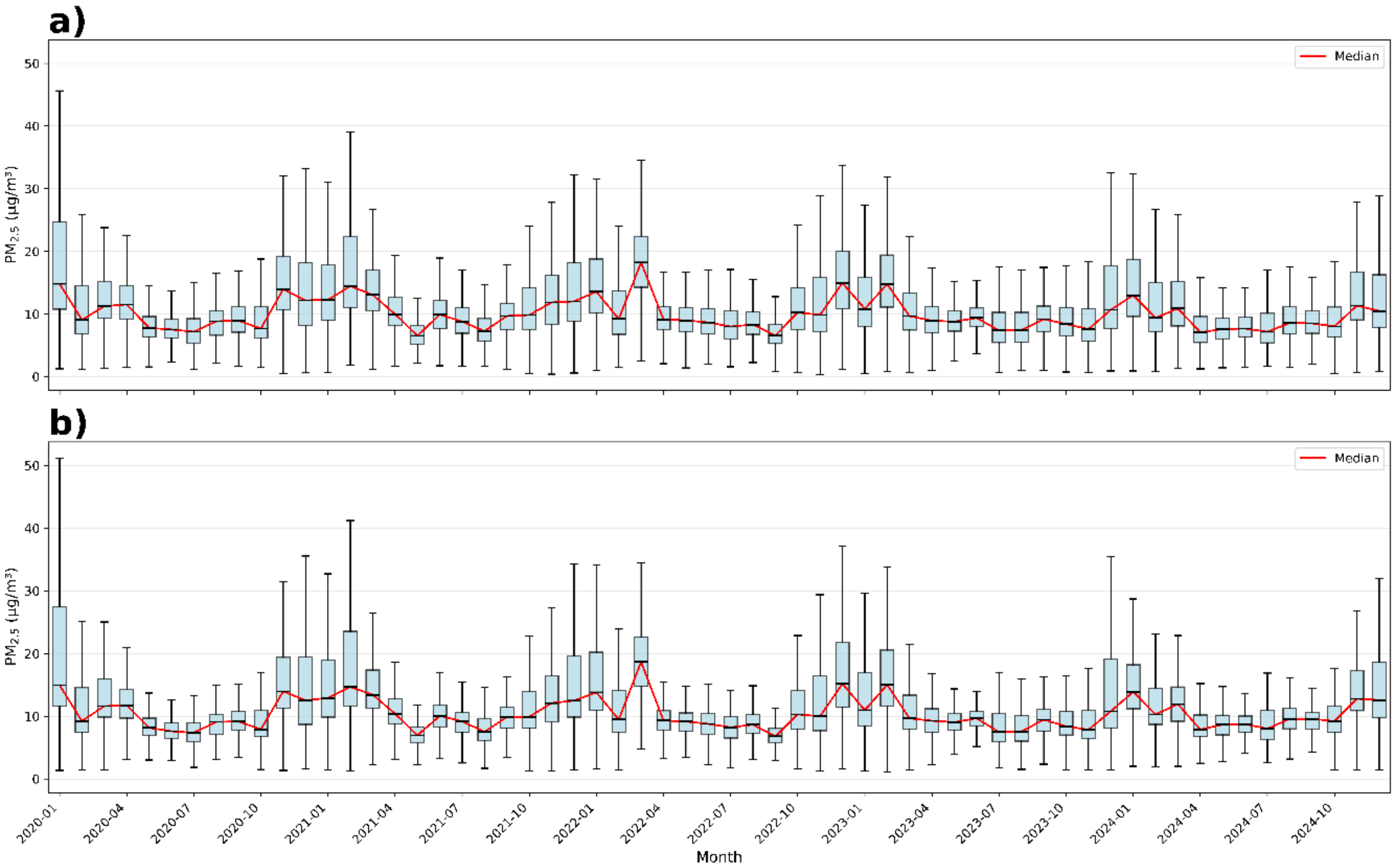

**Figure 8** Monthly distributions of **a)** observed $PM_{2.5}$ at EEA air quality monitoring stations and **b)** the BCNN mean $PM_{2.5}$ prediction in $\mu g/m^3$, sampled at the same station locations and months by nearest grid cell, January 2020 to December 2024. Boxes show the interquartile range across all stations in each month; the median is marked in red.

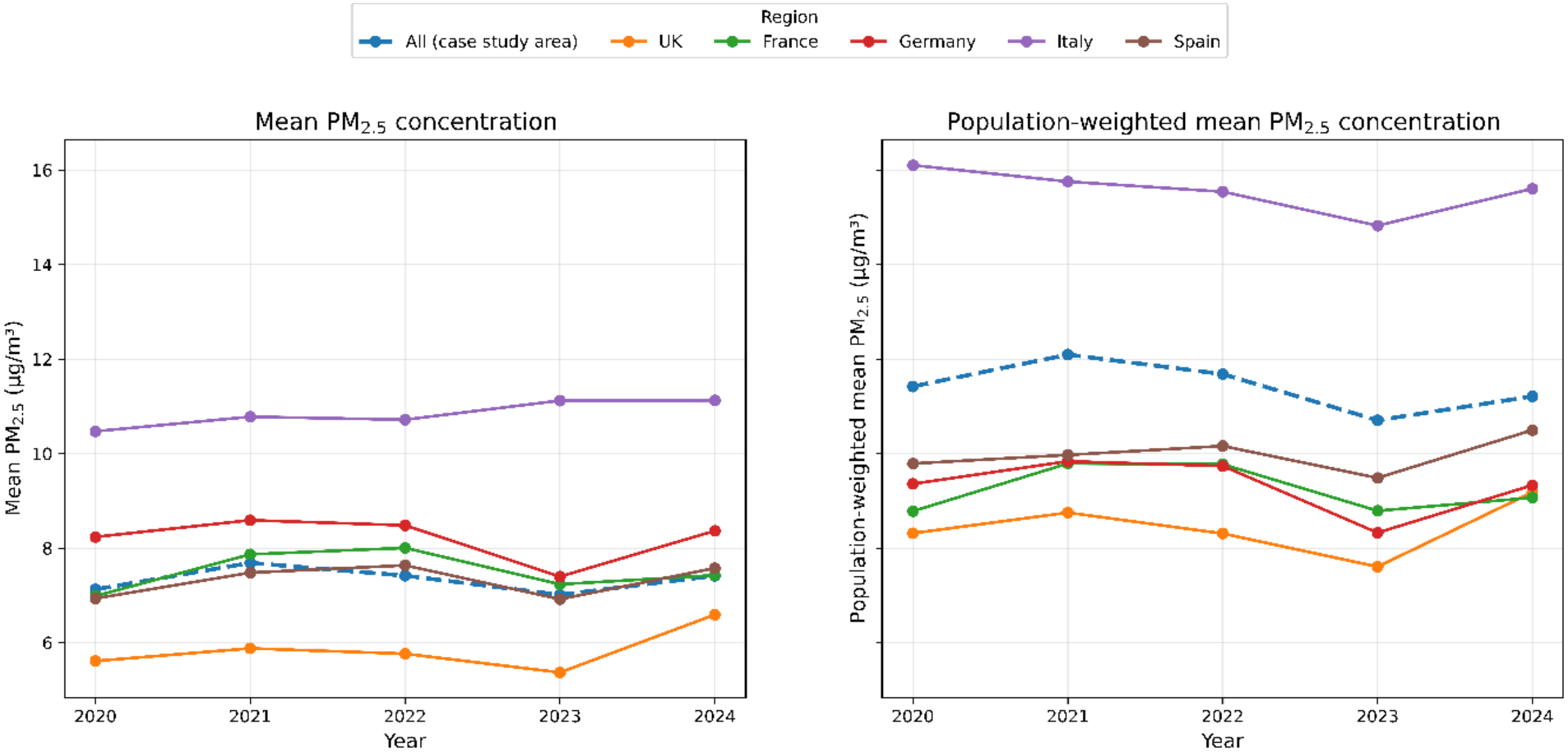

**Figure 9** 2020-2024 yearly mean $PM_{2.5}$ concentrations and population-weighted concentrations in $µg/m^3$ across the full case study domain and major EU countries (UK, France, Germany, Italy, Spain)

Figure 8 shows monthly distributions of observed $PM_{2.5}$ at EEA monitoring stations and the BCNN predicted means at the grid cells containing the same sites and at the same time of observation. Because most of these observations were randomly allocated to the training dataset, this comparison reflects the BCNN’s ability to correct CAMS $PM_{2.5}$ estimates towards real observations. The BCNN reproduces the observed seasonal cycle closely, including winter and summer variations. Additionally, the BCNN captures the observed monthly spread as well as the peak in March 2022.

Annual area-mean and population-weighted mean concentrations are shown in Figure 9 for the study domain and five major EU countries. Population-weighted concentrations exceed area mean across the case study with a difference of 3.77 $µg/m^3$ for the whole domain in the year 2024. This indicates that the most populated areas are exposed to the highest concentrations. Italy has the highest $PM_{2.5}$ concentrations on both measures, with its population-weighted exposure exceeding the 2030 EU limit of 10 $µg/m^3$ in each year. Of the countries individually analysed, UK has the lowest annual average concentrations. Overall, $PM_{2.5}$ concentrations rose from 2020, peaking in 2021 and thereafter follow a decreasing trend. Between 2020 and 2024, the domain-wide population-weighted exposure fell from 11.12 $µg/m^3$ to 10.36 $µg/m^3$.

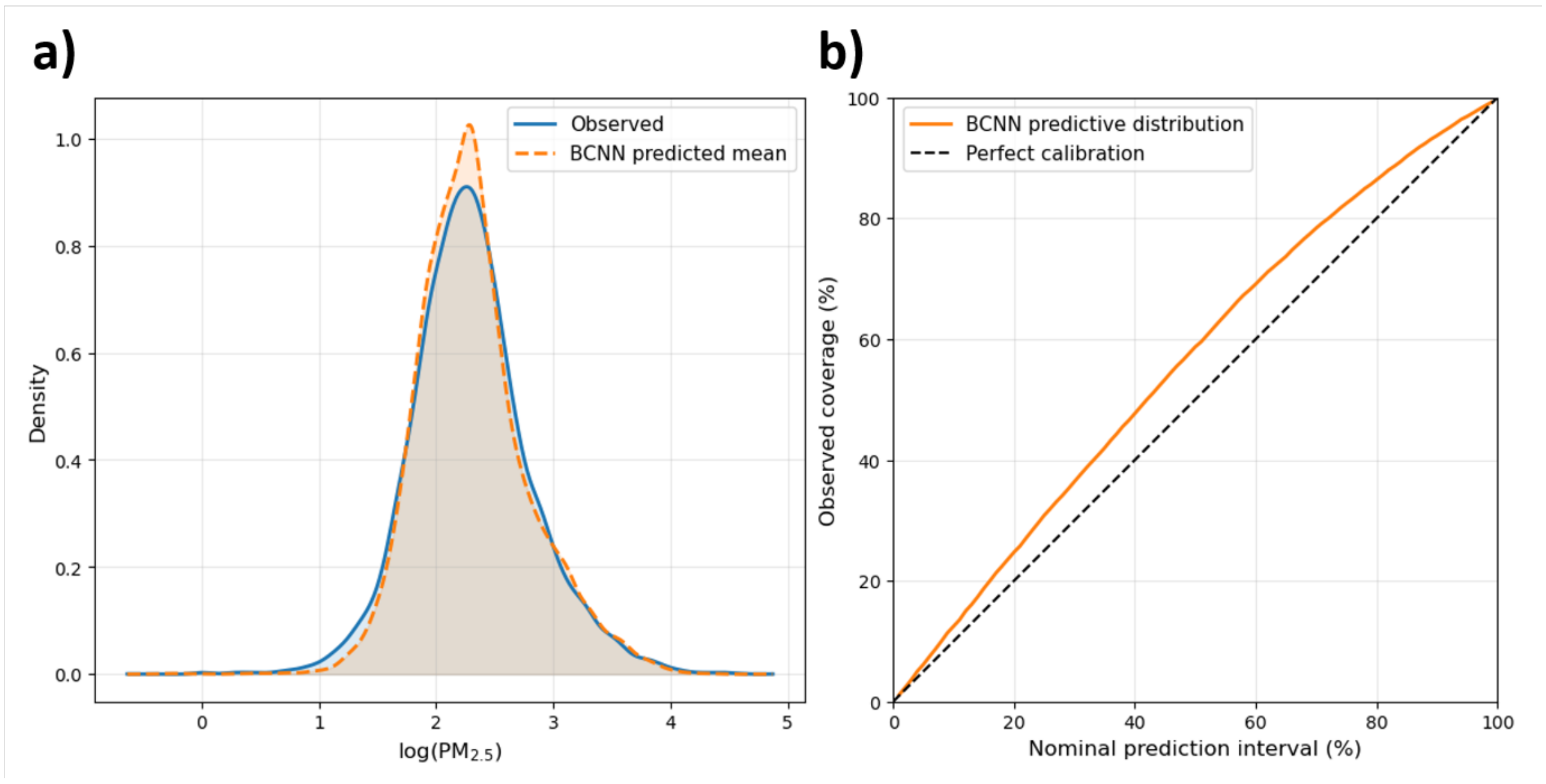

**Figure 10** Probabilistic predictions of the BCNN on the log scale against the random test set. **a)** Kernel density estimates of observed log $PM_{2.5}$ and of the BCNN predictive means. **b)** Empirical coverage of prediction intervals against their nominal level. The dashed line marks perfect calibration, points above it indicates intervals that are wider than necessary. Mean CRPS = 0.109 and mean log score = -0.250.

The distribution of BCNN predictive means closely resembles that of the observations (Figure 10a), though it is more sharply peaked which may be an artefact of plotting predictive means. It also under-represents the lowest concentrations, suggesting over-prediction of very low concentrations (log $PM_{2.5} < 1.5$). The prediction intervals are slightly conservative across all nominal levels (Figure 10b). The coverage is largest for central intervals and decreases towards the tails, giving an empirical coverage of 0.969 for the 95% interval. The mean CRPS was 0.109 on the log scale and the mean log score was −0.250.

# 4. Conclusion

In this report, we developed a two-stage probabilistic deep learning framework for $PM_{2.5}$ downscaling across Europe. Stage-1 reconstructed $PM_{2.5}$ observations missing from GM stations, increasing the total number of monitoring sites available for training and therefore the real constraints over the domain for downscaling. Stage-2 related these observations to coarse-resolution CAMS CTM output and high-resolution land use, population and meteorological covariates. A convolutional branch was used to automatically learn spatial representations directly from the gridded CAMS field, and a dense branch was used to process the auxiliary predictors. Predictive uncertainty was estimated through Monte Carlo dropout, a method of approximate Bayesian inference without requiring major architectural changes or cost.

The model achieved good deterministic accuracy ($R^2 = 0.814$, RMSE = 3.13 $\mu g/m^3$) and produced slightly conservative predictive intervals (95% coverage = 0.969). Performance was retained when predicting an unseen year ($R^2 = 0.699$, RMSE = 3.53 $\mu g/m^3$) but declined when predicting an unseen country during training ($R^2$ = 0.566, RMSE = 1.86 $\mu g/m^3$). Unlike previous applications of Bayesian deep learning to $PM_{2.5}$, which have largely addressed temporal forecasting or relied on dense, regularly distributed monitoring networks, the framework was applied across a continental domain with markedly uneven monitoring coverage to produce high resolution $PM_{2.5}$ exposure maps.

Every grid cell of the study domain is given a full predictive distribution which can be leveraged to better support policy makers, for example, when identifying pollutant hotspots, or assessing the exceedance of air quality thresholds. Overall, this study demonstrates that scalable deep learning and principled uncertainty quantification need not be traded against one another, and can produce high resolution exposure estimates that policy and epidemiological applications require.